\documentclass[conference,letterpaper]{IEEEtran}
\IEEEoverridecommandlockouts
\usepackage{amsmath,amssymb,graphicx,booktabs,array,cite,url}
\usepackage{pifont}
\usepackage[hidelinks]{hyperref}
\title{CEMA: Cross-Entity Multimodal Alignment for Local-Life Note Retrieval at AMAP}
\author{\IEEEauthorblockN{Yi Zou\IEEEauthorrefmark{1},
  Siyuan Wang\IEEEauthorrefmark{1}\thanks{\IEEEauthorrefmark{1}These authors contributed equally to this work.},
  Zhuang Yan\IEEEauthorrefmark{2}\thanks{\IEEEauthorrefmark{2}Corresponding author.}, Pengjie Wang}
\IEEEauthorblockA{AMAP, Alibaba Group, Beijing, China\\
  {\small\texttt{\{chuhuan.zy,tuolei.wsy,yanzhuang.yz,pengjie.wpj\}@alibaba-inc.com}}}}
\makeatletter
\renewcommand{\@IEEEauthorblockconfadjspace}{-0.85em}
\makeatother
\IEEEaftertitletext{\vspace{-1.85\baselineskip}}

\makeatletter
\def\ps@arxivfirstpage{%
  \ps@IEEEtitlepagestyle
  \def\@oddhead{\raisebox{0pt}[0pt][0pt]{\parbox[b]{\textwidth}{\centering\normalfont\footnotesize
    This work has been submitted to the IEEE for possible publication.\\
    Copyright may be transferred without notice, after which this version may no longer be accessible.\par}}}%
  \let\@evenhead\@oddhead}
\makeatother

\begin{document}
\bstctlcite{cemaIEEErefs}
\maketitle
\thispagestyle{arxivfirstpage}

\begin{abstract}
On mobility and local-service platforms such as AMAP, user-generated
photo-and-text \emph{notes}, physical points of interest, or POIs, and
in-store products reflect coupled facets of the same local-life intent.
Yet existing retrieval routes separate multimodal content matching from
geographic and collaborative signals, leaving these entities disconnected
and failing to capture shared experiences across distinct venues or
bridge note-to-note and POI-to-note queries. We present \textbf{CEMA},
short for \textbf{C}ross-\textbf{E}ntity \textbf{M}ultimodal
\textbf{A}lignment, a two-stage framework that unifies notes, POIs, and
auxiliary product semantics in a shared embedding space. Stage~1 adapts a
vision-language backbone through six generative tasks linking note
content, venue attributes, spatial cues, and product semantics. Stage~2
trains an independent shared encoder via weighted contrastive alignment
over session note clicks, product clicks, and POI navigation paired with
structured geographic and category negatives. Daily incremental offline
encoding and precomputed neighbor lists enable millisecond
identifier-based online retrieval over tens of millions of notes and
POIs. Offline experiments across multiple model scales show that CEMA
consistently outperforms lexical and pretrained multimodal baselines on
both retrieval directions. In an AMAP production A/B test, CEMA delivers
statistically significant lifts of 2.94\% in card PV\_CTR, 2.25\% in
card UV\_CTR, and 2.51\% in card clicks per user while improving feed
novelty, and has served full production traffic across AMAP homepage
discovery feeds for the past three months.
\end{abstract}

\begin{IEEEkeywords}
multimodal retrieval, item-to-item recommendation, representation learning
\end{IEEEkeywords}

\section{Introduction}
\label{sec:introduction}
On large mobility and local-service platforms such as AMAP, serving
hundreds of millions of users, daily journeys weave together discovering
places, purchasing local products and services, and browsing
user-generated photo-and-text posts called \emph{notes}. Across AMAP's
homepage feeds, spanning discovery, same-city, and nearby channels,
where to go, what to buy, and which experiences to read reflect three
coupled facets of the same local-life intent. Accordingly, candidate
generation must support two complementary routes alongside collaborative
channels before downstream ranking: note-to-note retrieval surfacing
related notes after a user reads a note, and POI-to-note retrieval
recommending experience notes after a user interacts with a point of
interest, or POI, during daily local discovery and cross-venue
exploration.

\begin{figure}[!htb]
\centering
\includegraphics[width=\columnwidth]{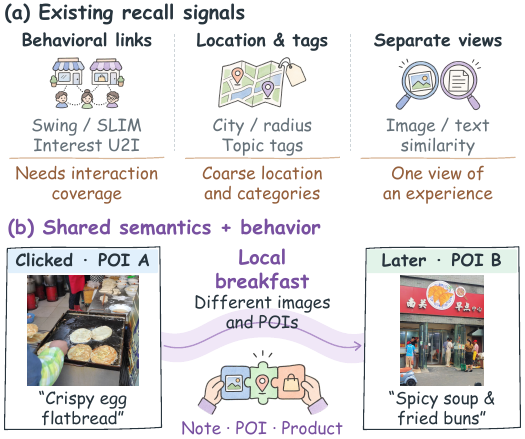}
\caption{Motivation for cross-entity multimodal retrieval. Existing routes
rely on behavioral, geographic, or separate modality signals. The lower
panel shows a real cross-POI click pair with different images and dishes,
illustrating a shared local-breakfast context across distinct venues.}
\label{fig:teaser}
\end{figure}

Yet industrial pipelines typically model these entity perspectives in
isolation: multimodal note retrieval focuses on images and
text~\cite{zhang2025notellm2,zhao2026uninote}, whereas geographic
recommendation models spatial proximity and visit
patterns~\cite{li2015rank,luo2021stan,du2023basm}.
Figure~\ref{fig:teaser}a summarizes the signals available to existing
routes and their limitations. Collaborative filtering captures observed
co-clicks~\cite{sarwar2001item,ning2011slim,ying2018graph} and venue
rules surface content at the same POI, but both rely on dense
interactions or shared venue identifiers, degrading on fresh or
long-tail notes and missing related experiences across other venues.
City, distance, and broad topic filters enforce coarse geographic bounds
without separating consumption scenarios, while lexical matching breaks
down under colloquial phrasing. General multimodal embedding
models~\cite{jiang2025vlm2vec,lin2025mm,zhang2025bridging,li2026qwen3}
align images and text broadly, without explicitly capturing how local
venues, in-store offerings, and subsequent user interests relate.
Figure~\ref{fig:teaser}b illustrates this gap with a real cross-POI
click transition on AMAP: after viewing a note on crispy egg flatbread
in Suqian, a user clicked a note on spicy soup and fried buns at another
breakfast shop in the same city. Despite disjoint dishes, images, and
venues, both reflect a shared local-breakfast exploration intent during
a city journey, yet character TF-IDF~\cite{salton1988term} ranks the follow-up note outside
the top 100 because of negligible lexical overlap.

Realizing unified cross-entity retrieval in production faces three
challenges. First, entity semantics are asymmetric: notes express lived
experiences through informal photos and colloquial text that omit
explicit locations or services, whereas POIs offer structured metadata
without experiential narrative, and products specify concrete offerings
that are too sparse to serve as standalone triggers. Second,
vision-language models excel when inspecting candidates jointly, yet
production matching requires \emph{independent} single-entity embeddings
whose inner products align with users' behavioral transitions rather
than topical similarity alone. Third, scoring tens of millions of notes
and POIs online with a large multimodal model violates strict homepage
latency budgets, even as daily inflows of new and edited notes require
continual index updates to preserve fresh catalog coverage without stale
representations.

Our core insight is that every note sits within a semantic triangle
linking places, products, and lived content. Notes capture experiential
context, POIs anchor physical location and commercial taxonomy, and
products or services specify concrete consumption intents that venue
metadata leaves ambiguous. Prior studies bring content semantics into
recommendation via generative note
representations~\cite{zhang2024notellm}, content and behavior
alignment~\cite{liu2024alignrec,liu2026gala}, joint content and POI
modeling~\cite{shao2026dpgr}, geographic
tokenization~\cite{jiang2026llm}, and business knowledge
graphs~\cite{deng2023construction}. Unlike standalone note encoders or
single-entity catalogs, unifying notes, POIs, and auxiliary product
semantics within one representation space enables retrieval to connect
related experiences across differences in wording, visual appearance,
and venue boundaries.

Guided by this insight, we propose \textbf{CEMA}, short for
\textbf{C}ross-\textbf{E}ntity \textbf{M}ultimodal \textbf{A}lignment,
a two-stage representation learning and serving framework. Stage~1
performs cross-entity semantic adaptation on a vision-language backbone
via generative tasks connecting note content, POI attributes, spatial
cues, and product semantics. Because generative adaptation does not
directly shape independent retrieval geometry and decoupling semantic
adaptation from contrastive matching benefits multimodal
embeddings~\cite{li2026compressing}, Stage~2 performs behavioral
contrastive alignment over observed session transitions with structured
negative sampling~\cite{yang2020mixed}, projecting all entities into a shared space. Daily
incremental offline encoding and precomputed neighbor lists then support
millisecond online retrieval by note or POI identifiers without live
inference.

Our main contributions are threefold:
\begin{itemize}
\item \textbf{Cross-Entity Semantic Modeling.} We cast local-life note
retrieval as a dual-trigger problem grounded in a unified semantic
triangle over notes, POIs, and products, where physical venues anchor
spatial context and commercial offerings act as auxiliary semantic and
behavioral bridges to connect shared intents across venues.

\item \textbf{Two-Stage Framework and Serving.} CEMA integrates six-task
cross-entity generative adaptation with weighted behavioral contrastive
alignment and structured negative sampling, coupled with daily
incremental offline encoding and millisecond identifier lookups at
platform scale.

\item \textbf{Offline Validation and Production Impact.} Offline
evaluations on a multi-million-note catalog and stage ablations confirm
consistent gains over lexical and pretrained multimodal baselines. More
importantly, in an AMAP homepage A/B test, CEMA delivers statistically
significant lifts of 2.94\% in card PV\_CTR, 2.25\% in card UV\_CTR,
2.51\% in card clicks per user, and 2.39\% in feed DAU while increasing
feed novelty, and has served full homepage traffic for the past three
months.
\end{itemize}

\section{Related Work}
\label{sec:related}

\subsection{Multimodal Recommendation and Note Retrieval}
Industrial candidate generation builds on collaborative item
associations~\cite{sarwar2001item,ning2011slim,yang2020swing} as well as deep neural,
graph, and multi-interest
encoders~\cite{covington2016deep,ying2018graph,li2019multi,badrinath2025omnisage}. While
effective under dense feedback, pure interaction models degrade on fresh
or long-tail content. Multimodal recommenders therefore integrate visual
and textual features into collaborative
ranking~\cite{he2016vbpr,wei2019mmgcn}, construct or denoise semantic item
graphs~\cite{zhang2021mining,zhou2023tale}, and align content features with
behavioral representations~\cite{zhou2023bootstrap,liu2024alignrec}. More
recently, large language and vision-language backbones have been adapted
directly to note and industrial retrieval. NoteLLM~\cite{zhang2024notellm}
combines generative compression with contrastive learning, and
NoteLLM-2~\cite{zhang2025notellm2} enhances multimodal note embeddings to
mitigate visual neglect. UniNote~\cite{zhao2026uninote} follows
contrastive fine-tuning with ranking-oriented reinforcement learning,
while CAMIE~\cite{liu2026camie} and GALA~\cite{liu2026gala} align
multimodal item features with user engagement. However, these methods
primarily encode items within a single note or product catalog from
within-domain interactions, leaving venue context and cross-shop
consumption transitions underexplored. By contrast, CEMA unifies notes,
POIs, and auxiliary products in one space to serve both note and POI
triggers across distinct local venues and user intents.

\subsection{Multimodal Representations and Cross-Entity Retrieval}
Vision-language pretraining~\cite{radford2021learning,li2023blip,liu2023visual}
and decoder-based encoder adaptation~\cite{behnamghader2024llm2vec,wang2024improving}
enabled universal multimodal
embeddings~\cite{jiang2025vlm2vec,lin2025mm,zhang2025bridging,li2026qwen3}.
CoMa~\cite{li2026compressing} further demonstrates the advantage of
decoupling generative pretraining from contrastive matching, though
generic embeddings omit local-service domain structure and behavioral
transition priors. In local recommendation, spatiotemporal models encode
geography and visit sequences~\cite{li2015rank,luo2021stan,du2023basm},
LGSID~\cite{jiang2026llm} injects spatial relations into tokenized item
IDs, and DPGR~\cite{shao2026dpgr} jointly models content and POI
sessions for generative retrieval. Business knowledge
graphs~\cite{wang2019kgat,deng2023construction} similarly highlight the
value of typed entity links. While cross-attention rerankers are
effective on small candidate sets, platform-scale candidate generation
requires decoupled single-entity encoders. Unlike discrete ID
tokenization or knowledge-graph pretraining alone, CEMA embeds place
and product semantics directly into independent entity vectors, working
naturally with vector indexing
systems~\cite{malkov2020efficient,johnson2021billion} to precompute
neighbor lists for fast online identifier lookup at platform scale
under strict latency budgets.

\section{Method}
\label{sec:method}
\begin{figure*}[t]
\centering
\includegraphics[width=\textwidth]{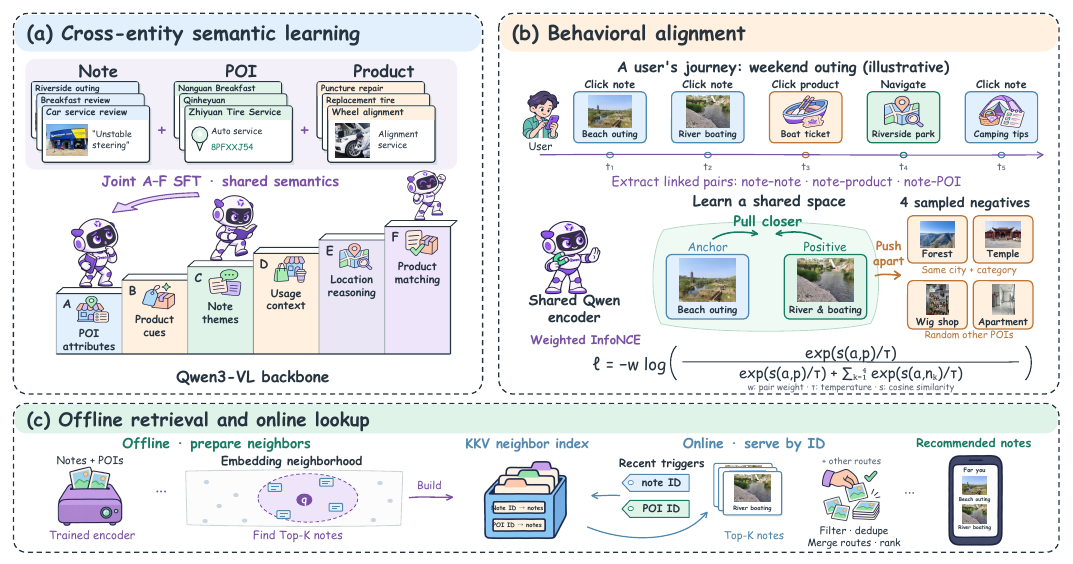}
\caption{Overview of cross-entity multimodal retrieval.
(a) Six jointly trained generative tasks connect notes, POIs, and products.
(b) Behavioral positives and sampled negatives align independently encoded
entities in a shared embedding space; the timeline is illustrative and the
six-object example is a real training group.
(c) Offline retrieval prepares note lists for online lookup by recent note
or POI IDs, followed by filtering, merging, and ranking.}
\label{fig:overview}
\end{figure*}

Figure~\ref{fig:overview} illustrates CEMA, our cross-entity representation
learning and retrieval framework. A unified serialization format brings
notes, POIs, and products into a single multimodal language model. As
shown in Figure~\ref{fig:overview}a, six jointly trained generative tasks
first build semantic connections across these entities. In the second
stage, illustrated in Figure~\ref{fig:overview}b, we initialize an
independent entity encoder from the adapted model and align its embedding
space with behavioral positives and explicitly sampled negatives. Finally,
Figure~\ref{fig:overview}c outlines how daily offline encoding and
neighbor precomputation enable millisecond lookups over tens of millions
of notes and POIs.

\subsection{Preliminaries and Problem Formulation}
\label{sec:problem}
Let $\mathcal{N}$, $\mathcal{P}$, and $\mathcal{S}$ denote the sets of
notes, POIs, and commercial products or local services, respectively. We
serialize each entity $x\in\mathcal{N}\cup\mathcal{P}\cup\mathcal{S}$ into
a unified multimodal prompt containing its entity type, spatial location
code, and modality attributes. Specifically, a note combines its linked
venue's location code with user photos and textual content; a POI
combines its location code with venue photos, name, category, region,
address, and tags; and a product combines its venue's location code with
product photos, name, category, description, and venue name. The location
field stores a plain-text Plus Code derived from geographic
coordinates~\cite{googleopenlocationcode}, providing spatial context
directly to the backbone without training a dedicated neural coordinate
encoder module.

At serving time, a trigger $q\in\mathcal{N}\cup\mathcal{P}$ represents a
recently viewed note or an interacted POI, and the goal is to retrieve $K$
notes from an eligible pool $\mathcal{C}(q)\subseteq\mathcal{N}$. Given a
shared encoder outputting unit vectors $z(x)\in\mathbb{R}^d$, retrieval is
formulated as
\begin{equation}
\operatorname{Retrieve}_K(q)
=\operatorname{TopK}_{n\in\mathcal{C}(q)}\;z(q)^\top z(n).
\label{eq:retrieval}
\end{equation}
Notes and POIs serve as both training entities and retrieval triggers,
whereas products act as auxiliary semantic and behavioral bridges during
training to connect note experiences with concrete local-service
consumption intents.

\subsection{Stage One: Cross-Entity Semantic Adaptation}
\label{sec:sft}
The first stage adapts a pretrained multimodal language model to the
relationships among user notes, physical venues, and local offerings. We
jointly train six generative tasks summarized in
Table~\ref{tab:semantic-tasks} for cross-entity adaptation.

\begin{table}[t]
\caption{Six generative tasks for cross-entity semantic adaptation.}
\label{tab:semantic-tasks}
\centering
\footnotesize
\setlength{\tabcolsep}{3.5pt}
\renewcommand{\arraystretch}{1.15}
\begin{tabular*}{\columnwidth}{@{\extracolsep{\fill}}cll@{}}
\toprule
\textbf{Task} & \textbf{Cross-Entity Link} & \textbf{Generative Objective} \\
\midrule
\multicolumn{3}{@{}l}{\textit{Place and spatial grounding}} \\
A & Note $\rightarrow$ POI & Predict POI name, category, and region \\
C & POI $\rightarrow$ Note & Summarize common themes across linked notes \\
E & Note $\rightarrow$ Location & Recover 6-char Plus Code prefix with evidence \\
\midrule
\multicolumn{3}{@{}l}{\textit{Product and consumption bridging}} \\
B & Note $\rightarrow$ Product & Infer product category, features, and scenarios \\
D & Product $\rightarrow$ Note & Predict suitable note styles and venue types \\
\midrule
\multicolumn{3}{@{}l}{\textit{Intra-venue disambiguation}} \\
F & Note $\leftrightarrow$ Offerings & Select matching venue product with rationale \\
\bottomrule
\end{tabular*}
\end{table}

Tasks A, C, and E link notes with places via venue attributes, recurring
themes, and spatial cues. Task A predicts the linked POI's standard name,
category, and region from a note and its location field. Task C operates
in reverse: given a POI, the model predicts themes supported by multiple
linked notes, establishing a semantic bridge for retrieving notes from POI
triggers. Task E selects notes containing explicit place mentions, hides
the structured location field, and asks the model to recover a six
character Plus Code prefix together with supporting textual evidence
from the note.

Tasks B and D establish bidirectional links between colloquial experience
notes and structured offerings. Task B infers product categories, key
features, and usage scenarios directly from a note, while Task D predicts
the note styles and venue contexts where a given product or service
applies.

Task F resolves fine distinctions among offerings within the same venue.
In the automotive example of Figure~\ref{fig:overview}a, a note describes
unstable steering, vehicle drift, and improvements after service, while
the three candidates from the same repair shop are wheel alignment, tire
replacement, and puncture repair. The model selects the matching service
and cites supporting text from the note. Because all candidates share the
same POI, venue identity alone cannot decide the match, forcing the model
to identify the specific service.

All six tasks share a unified prompt format. Given content $x$,
instruction $u$, and target $y$, we minimize
\begin{equation}
\mathcal{L}_{\mathrm{SFT}}
=-\mathbb{E}_{(x,u,y)}\!\left[
\sum_t \log p_\theta(y_t\mid x,u,y_{<t})\right].
\label{eq:sft}
\end{equation}
Each target provides the expected answer and rationale, with loss applied
only to answer tokens before transferring the adapted backbone weights
to initialize Stage~2.

\subsection{Stage Two: Behavioral Contrastive Alignment}
\label{sec:alignment}
Generative adaptation differs from retrieval in two respects. Tasks like F
can jointly inspect a note alongside candidate items, whereas online
retrieval requires independent encoding for each entity. Furthermore,
content similarity does not automatically match users' subsequent click
behavior. The second stage bridges both gaps by training a shared
independent encoder with observed behavioral associations.

Each entity is fed with its serialized content and a unified encoding
instruction. Let $H_\theta(x)$ denote the last hidden states of the
backbone. Under causal attention, the final valid input token attends to
all preceding multimodal context. We pool this token, apply a shared
linear projection $W$, and normalize the vector into $\mathbb{R}^{512}$:
\begin{equation}
h_\theta(x)=H_\theta(x)_{t_{\mathrm{last}}},
\qquad
z(x)=\frac{Wh_\theta(x)}{\|Wh_\theta(x)\|_2}.
\label{eq:embedding}
\end{equation}
Notes, POIs, and products share both $\theta$ and $W$, projecting all
three entity types into one unified representation space.

Each training group consists of a note anchor $a_i\in\mathcal{N}$, one
behaviorally linked positive $p_i$, and four explicit negatives
$n_{i1},\ldots,n_{i4}$. We construct positive pairs from three directed
behavioral relations observed on the same device within a shared session.
Successive note clicks pair two distinct notes clicked 1 second to
30 minutes apart under a common session chain identifier, assigned weight
$w_i=1$. Subsequent product clicks pair a note with a product clicked at
the same POI within 1 second to 10 minutes, weighted at $w_i=0.5$.
Likewise, subsequent POI navigation pairs a note with a navigation
request to its POI under the same session and timing rules, also weighted
at $w_i=0.5$. Successive note clicks directly supervise primary note
retrieval, whereas product clicks and POI navigation extend supervision
toward offerings and physical visits with moderated half-weight scaling.

All four negatives match the entity type of the positive target. We first
sample two candidates from the positive's city and broad POI category,
then draw the remaining two randomly from other POIs, backfilling
randomly when those pools are scarce. We exclude the anchor's POI, the
positive's POI, and POIs linked to the anchor, combining plausible local
competitors with random negative catalog distractors.

Figure~\ref{fig:overview}b displays an actual training group. The anchor
describes an artificial beach suitable for children and camping, and the
positive is a subsequently clicked note about riverside play and boating
at the same scenic area. Its two city and category negatives cover a
forest and a temple, while the two random negatives cover a wig shop and
local lodging.

We encode all six entities independently, compute cosine similarities
$s(u,v)=z(u)^\top z(v)$, and optimize weighted
InfoNCE~\cite{oord2018representation} over the five group candidates:
\begin{equation}
\ell_i=-\log
\frac{\exp(s(a_i,p_i)/\tau)}
{\exp(s(a_i,p_i)/\tau)+\sum_{j=1}^{4}\exp(s(a_i,n_{ij})/\tau)},
\label{eq:contrastive}
\end{equation}
\begin{equation}
\mathcal{L}_{\mathrm{ret}}=\frac{1}{B}\sum_{i=1}^{B}w_i\ell_i,
\label{eq:weighted-loss}
\end{equation}
where $B$ is the batch group count and $\tau=0.07$. Each denominator uses
only the four explicit negatives without adding other batch or device
items, keeping our geographic, category, and POI exclusion rules
strictly controlled.

\begin{table*}[t]
\caption{Retrieval of subsequently clicked notes. R denotes recall and N denotes normalized discounted cumulative gain.
Scores are query averages (\%). Bold marks column maxima within each scope at the displayed precision.}
\label{tab:main-retrieval}
\centering
\small
\setlength{\tabcolsep}{2pt}
\renewcommand{\arraystretch}{0.96}
\begin{tabular*}{\textwidth}{@{\extracolsep{\fill}}l rrr@{\hspace{.65em}}rrr@{\hspace{1.2em}}rrr@{\hspace{.65em}}rrr@{}}
\toprule
 & \multicolumn{6}{c}{\textbf{Note $\rightarrow$ note}} & \multicolumn{6}{c}{\textbf{POI $\rightarrow$ note}} \\
\cmidrule(lr){2-7}\cmidrule(l){8-13}
Method & R@10 & R@50 & R@100 & N@10 & N@50 & N@100 & R@10 & R@50 & R@100 & N@10 & N@50 & N@100 \\
\midrule
\multicolumn{13}{c}{\textbf{Full catalog}} \\
Character TF--IDF         & 11.71 & 21.31 & 26.79 & 9.17 & 11.87 & 13.06 & 8.79 & 18.08 & 23.39 & 6.28 & 8.60 & 9.67 \\
Qwen3-VL-2B-Instruct      & 0.40 & 0.86 & 1.07 & 0.37 & 0.48 & 0.52 & 0.14 & 0.19 & 0.25 & 0.10 & 0.11 & 0.12 \\
GME-Qwen2-VL-2B-Instruct  & 14.12 & 22.97 & 26.85 & 11.55 & 14.04 & 14.92 & 22.85 & 29.12 & 31.59 & 21.09 & 22.44 & 22.97 \\
Qwen3-VL-Embedding-2B     & 15.17 & 23.67 & 27.27 & 12.19 & 14.61 & 15.42 & 23.02 & 29.34 & 32.04 & 21.10 & 22.50 & 23.09 \\
Qwen3-VL-Embedding-8B     & 18.93 & 29.25 & 33.66 & 15.30 & 18.29 & 19.28 & 27.54 & 33.89 & 36.67 & 25.69 & 27.13 & 27.74 \\
\addlinespace[2pt]
CEMA-2B                   & 57.09 & 73.38 & 75.29 & 43.55 & 48.69 & 49.16 & 47.07 & 51.98 & 53.43 & 43.71 & 44.74 & 45.06 \\
CEMA-4B                   & 58.22 & 74.34 & 76.38 & 44.43 & 49.55 & 50.05 & 47.59 & 52.69 & 54.38 & 44.53 & 45.62 & 46.00 \\
CEMA-8B                   & \textbf{58.40} & \textbf{74.75} & \textbf{76.78} & \textbf{44.66} & \textbf{49.83} & \textbf{50.34} & \textbf{47.89} & \textbf{53.00} & \textbf{54.55} & \textbf{44.87} & \textbf{45.93} & \textbf{46.29} \\
\midrule
\multicolumn{13}{c}{\textbf{Same city}} \\
Character TF--IDF         & 21.16 & 41.58 & 50.85 & 15.62 & 21.49 & 23.56 & 15.25 & 28.49 & 35.27 & 10.85 & 14.27 & 15.66 \\
Qwen3-VL-2B-Instruct      & 2.34 & 5.18 & 7.55 & 1.77 & 2.55 & 3.05 & 0.61 & 1.53 & 2.56 & 0.43 & 0.66 & 0.86 \\
GME-Qwen2-VL-2B-Instruct  & 21.93 & 38.98 & 46.73 & 16.87 & 21.74 & 23.48 & 28.85 & 38.41 & 43.27 & 25.41 & 27.79 & 28.82 \\
Qwen3-VL-Embedding-2B     & 24.72 & 42.13 & 50.15 & 18.94 & 23.98 & 25.79 & 27.50 & 36.37 & 41.04 & 24.16 & 26.38 & 27.39 \\
Qwen3-VL-Embedding-8B     & 27.41 & 45.24 & 53.01 & 21.12 & 26.33 & 28.08 & 31.49 & 40.08 & 44.01 & 28.52 & 30.67 & 31.54 \\
Swing                     & 29.39 & 31.48 & 31.56 & 25.14 & 25.61 & 25.63 & 28.57 & 36.51 & 38.23 & 23.81 & 26.08 & 26.54 \\
\addlinespace[2pt]
CEMA-2B                   & 58.79 & 75.77 & 78.09 & 44.58 & 49.97 & 50.54 & 50.01 & 55.95 & 58.10 & 45.75 & 47.25 & 47.74 \\
CEMA-4B                   & 60.09 & 77.42 & 80.20 & 45.57 & 51.09 & 51.76 & 50.69 & 57.28 & 59.96 & 46.66 & 48.35 & 48.98 \\
CEMA-8B                   & 60.22 & 77.60 & \textbf{80.29} & 45.75 & 51.29 & 51.94 & 50.95 & 57.37 & 59.83 & \textbf{46.97} & 48.58 & 49.16 \\
\addlinespace[2pt]
CEMA-2B + Swing           & \textbf{61.76} & \textbf{78.03} & 80.10 & \textbf{47.50} & \textbf{52.67} & \textbf{53.19} & \textbf{50.97} & \textbf{60.73} & \textbf{63.58} & \textbf{46.97} & \textbf{49.35} & \textbf{50.02} \\
\bottomrule
\end{tabular*}
\end{table*}

\subsection{Incremental Offline Indexing and Online Retrieval}
\label{sec:serving}
Independent encoding decouples heavy multimodal inference from live
traffic, scaling to tens of millions of notes and POIs. As shown in
Figure~\ref{fig:overview}c, a daily pipeline persists existing entity
vectors in distributed storage, encodes only newly published or edited
notes, and runs offline nearest-neighbor search to refresh top-$K$
candidate lists for both note and POI triggers. Caching static vectors
keeps daily compute proportional to catalog churn rather than total
corpus size.

Following eligibility and quality filtering, these precomputed neighbor
lists are published to a distributed KKV index keyed by trigger ID. At
request time, the serving engine reads recent note and POI identifiers
from user history, fetches candidate lists in milliseconds without live
multimodal inference, and applies geographic filtering, exposure
deduplication, and multi-route merging prior to final homepage ranking.

\section{Experiments}
\label{sec:experiments}

\subsection{Experimental Setup}
\label{sec:exp-setup}
Stage~1 trains on roughly 260K instruction examples spanning the six tasks
in Table~\ref{tab:semantic-tasks}, while Stage~2 uses 26.7K behavioral
groups constructed from one day of note clicks, product clicks, and POI
navigation. We train the 2B, 4B, and 8B Qwen3-VL-Instruct variants~\cite{bai2025qwen3vl} with
ms-swift across 32 NVIDIA H20 GPUs with 141~GB memory each on four nodes,
updating the language backbone in BF16 with batch size 32 and cosine
scheduling. Stage~2 attaches a shared 512-dimensional projection head with
$\tau=0.07$ and weights 1.0 for note clicks and 0.5 for product clicks and navigation.

Retrieval evaluation fixes a 3.03M-note catalog with 10,000 note
triggers and 10,000 POI triggers, using subsequent note clicks over the
next eight days as relevance labels. Candidate pools retain notes from
training or query POIs while excluding the query note itself. We run
exact ranking across full-catalog and same-city scopes, with 9,888 note
and 9,806 POI triggers having positives, reporting Recall for coverage
and NDCG for top ranking at 10, 50, and 100 over all valid queries.

\subsection{Main Results}
\label{sec:exp-main}
Table~\ref{tab:main-retrieval} compares CEMA against character TF-IDF,
the unadapted 2B instruction backbone, and pretrained multimodal
retrievers, namely GME~\cite{zhang2025bridging} using the cover photo
and Qwen3-VL-Embedding~\cite{li2026qwen3} using up to two photos like
CEMA. Across both scopes and trigger types, every CEMA variant exceeds
all lexical and pretrained baselines by wide margins, confirming that
unifying place, product, and note semantics with behavioral alignment
captures cross-venue intent beyond surface visual or textual overlap.
Compact CEMA-2B reaches 57.09\% and 47.07\% full-catalog Recall@10 for
note and POI triggers, beating Qwen3-VL-Embedding-8B by over 38 and 19
points, while raising POI NDCG@100 from 23.09\% of Qwen3-VL-Embedding-2B
to 45.06\%; scaling to CEMA-8B reaches 58.40\% and 46.29\%. Under
same-city retrieval, CEMA-2B alone nearly doubles Swing's Recall@10 as
co-click graphs struggle on sparse cross-venue paths. Fusing CEMA-2B
with Swing via equal-weight reciprocal rank fusion~\cite{cormack2009rrf}
with $k=60$ over top-100 lists lifts note-trigger Recall@10 to 61.76\%
and POI-trigger Recall@100 to 63.58\%, proving clear complementary gains
in homepage feeds.

\subsection{Ablation Study}
\label{sec:exp-ablation}
Table~\ref{tab:stage-retrieval}a validates our two-stage design on
CEMA-2B. Stage~1 instruction tuning lifts full-catalog note-trigger
Recall@10 from 0.40\% to 4.79\%, instilling cross-entity semantics, yet
leaves its 2,048-dimensional hidden states unaligned for click
transitions; Stage~2 behavioral alignment with the 512-dimensional
projection drives the jump to 57.09\% for note triggers and 47.07\% for
POI triggers, proving both essential.

Table~\ref{tab:stage-retrieval}b isolates each supervision source at
matched update counts. Even with product clicks retained in Stage~2,
dropping Stage~1 product tasks B, D, and F lowers full-catalog NDCG@10
by 2.69 points for POI triggers and 0.86 for note triggers, and costs
2.82 points on same-city POI triggers, showing products act as fine
semantic bridges. Removing Stage~2 navigation pairs cuts POI-trigger
NDCG@10 by 0.45 points, showing visit logs sharpen venue alignment.

\begin{table}[!htb]
\caption{CEMA-2B training ablations. R denotes Recall and N denotes NDCG.
Panel (a) reports scores as percentages. Panel (b) reports changes from
the full model in percentage points.}
\label{tab:stage-retrieval}
\centering
\footnotesize
\setlength{\tabcolsep}{2.5pt}
\begin{tabular*}{\columnwidth}{@{\extracolsep{\fill}}llrrrrr@{}}
\toprule
 & & \multicolumn{3}{c}{\textbf{(a) Checkpoints}} &
     \multicolumn{2}{c}{\textbf{(b) Source removed}} \\
\cmidrule(lr){3-5}\cmidrule(l){6-7}
Scope & Metric & Base & +S1 & +S2 & S1 product & S2 navigation \\
\midrule
\multicolumn{7}{c}{\textit{Note $\rightarrow$ note}} \\
Full catalog & R@10 & 0.40 & 4.79 & \textbf{57.09} & $-1.00$ & $-0.15$ \\
             & N@10 & 0.37 & 3.98 & \textbf{43.55} & $-0.86$ & 0.00 \\
\addlinespace[2pt]
Same city    & R@10 & 2.34 & 8.46 & \textbf{58.79} & $-1.08$ & $-0.15$ \\
             & N@10 & 1.77 & 6.71 & \textbf{44.58} & $-0.91$ & $-0.01$ \\
\midrule
\multicolumn{7}{c}{\textit{POI $\rightarrow$ note}} \\
Full catalog & R@10 & 0.14 & 0.55 & \textbf{47.07} & $-1.58$ & $-0.37$ \\
             & N@10 & 0.10 & 0.41 & \textbf{43.71} & $-2.69$ & $-0.45$ \\
\addlinespace[2pt]
Same city    & R@10 & 0.61 & 2.72 & \textbf{50.01} & $-1.68$ & $-0.27$ \\
             & N@10 & 0.43 & 1.84 & \textbf{45.75} & $-2.82$ & $-0.43$ \\
\bottomrule
\end{tabular*}
\end{table}

\subsection{Further Analysis}
\label{sec:exp-analysis}
\textit{Do trigger photos matter beyond text and venue context?}
As motivated earlier, notes capture lived experiences through informal
photos alongside colloquial text that often omits key details. To test
whether CEMA exploits visual cues rather than text or location alone,
we perturb only the trigger note's photos while holding its text,
location code, and candidate vectors fixed in
Fig.~\ref{fig:trigger-photos}. Removing photos lowers Recall@10 by
5.70 points on the full catalog and 5.81 in the same city. Swapping in
photos from another note in the same city and category lowers Recall@10
by 2.56 and 2.62 points, respectively. By contrast, removing photos
reduces Recall@100 by only 0.81 and 0.84 points in those two settings.
Whereas category-matched swaps preserve broad style, the sharper top-ten
drop proves note photos sharpen intent ranking toward top positions.
Because casual posts rely on brief captions and venue tags, visual cues
fill descriptive gaps alongside product semantics.

For two of its four Stage~2 negatives, CEMA-2B favors items from the
positive's city and POI category. Sampling all four at random lowers
full-catalog note-trigger Recall@10 from 57.09\% to 50.94\%
(Fig.~\ref{fig:negative-sampling}). Even when retrieval is restricted to
the trigger's city, note-trigger Recall@10 falls by 6.39 points and
POI-trigger NDCG@10 by 7.25 points.

\begingroup
\setlength{\intextsep}{6pt}
\begin{figure}[!htb]
\centering
\setlength{\abovecaptionskip}{3pt}
\includegraphics[width=\columnwidth,trim=0bp 2bp 0bp 3bp,clip]{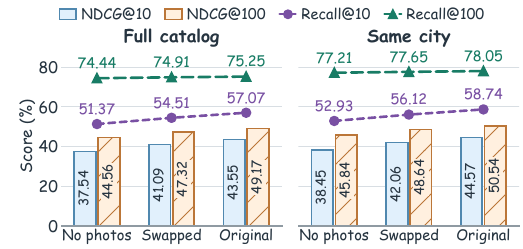}
\caption{Effect of trigger photos on note-to-note retrieval with CEMA-2B.
Swapped photos come from another note in the same city and POI category
with the same number of photos.}
\label{fig:trigger-photos}
\smallskip
\includegraphics[width=\columnwidth]{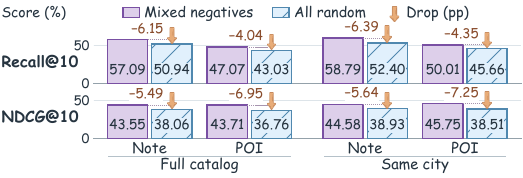}
\caption{CEMA-2B negative sampling. Arrows give the drop in percentage
points before rounding. Arrow by
\href{https://www.flaticon.com/free-icon/arrow-down_15100172}{Vector Squad on Flaticon}.}
\label{fig:negative-sampling}
\end{figure}
\endgroup

\subsection{Online Deployment}
\label{sec:online}
\textit{Deployment.} Given high online throughput and strict AMAP
homepage latency limits, we deploy our trained CEMA-2B model instead of
4B or 8B, trailing CEMA-8B by only 1.31 Recall@10 points for notes and
0.82 for POIs while slashing daily GPU encoding cost across tens of
millions of entities. Daily pipelines persist static vectors in
distributed storage so compute scales with churn, encode new or edited
notes from photos and text alongside updated POI data and photos, and
run offline HNSW~\cite{malkov2020efficient} to store top-100 local IDs
and scores per trigger in a distributed key--key--value index. Live
requests fetch lists by recent IDs at millisecond latency without online
inference. The ranker then scores candidates from all channels.

\textit{Online results.} In a five-day A/B test, control and treatment
each received 9\% of AMAP homepage traffic using existing channels,
while treatment added CEMA-2B. Across discovery, same-city, and nearby
feeds, impression-level and user-level card CTR, card clicks per user,
and feed daily active users rose by 2.94\%, 2.25\%, 2.51\%, and 2.39\%,
all statistically significant in Table~\ref{tab:online-exposure}, while
card impressions per user shifted nonsignificantly by $-0.42\%$, showing
that engagement lifts stem from higher relevance rather than exposure
load. Within treatment, CEMA contributed 3.68\% of exclusive impressions
yet drove 5.14\% of clicks at a 3.53\% CTR versus 2.53\% overall.
Unseen-note impression share grew from 96.5\% to 97.7\% and unseen-POI
share from 80.3\% to 81.4\%, while distinct second-level categories held
at 4.54 versus 4.55 and effective discovery at 1.62\% versus 1.61\%,
expanding cross-venue novelty without narrowing topic breadth. The
channel has served full production traffic across discovery, same-city,
and nearby feeds on the AMAP homepage for three months.

\begin{table}[!htb]
\caption{Five-day AMAP homepage A/B test. Lift is relative to control.
A check and a cross denote significant and nonsignificant changes, respectively.}
\label{tab:online-exposure}
\centering
\small
\begin{tabular*}{\columnwidth}{@{\extracolsep{\fill}}lrc@{}}
\toprule
\textbf{Feed metric} & \textbf{Relative lift} & \textbf{Significant} \\
\midrule
Card CTR (clicks / impressions) & $+2.94\%$ & \ding{51} \\
Card CTR (clickers / exposed users) & $+2.25\%$ & \ding{51} \\
Card clicks per user & $+2.51\%$ & \ding{51} \\
Feed daily active users & $+2.39\%$ & \ding{51} \\
Card impressions per user & $-0.42\%$ & \ding{55} \\
\bottomrule
\end{tabular*}
\end{table}

\section{Conclusion}
\label{sec:conclusion}
We presented CEMA, a cross-entity multimodal alignment framework deployed
at AMAP for note-to-note and POI-to-note retrieval across local-life
feeds. By unifying notes, POIs, and auxiliary product semantics through
six-task generative adaptation and weighted behavioral contrastive
alignment, CEMA connects related experiences across distinct venues and
serves tens of millions of notes and POIs via daily incremental encoding
and millisecond identifier lookups. Offline evaluations across 2B to 8B
scales, supervision ablations, and fusion with Swing confirm consistent
gains and complementarity, while AMAP homepage deployment delivers
significant CTR, engagement, and novelty lifts over three months of full
traffic. Separating cross-entity semantic grounding from behavioral
alignment offers a scalable blueprint for future triggers.

\clearpage
\IEEEtriggeratref{23}
\bibliographystyle{IEEEtran}
\bibliography{references}

\begin{thebibliography}{10}
\providecommand{\url}[1]{#1}
\csname url@samestyle\endcsname
\providecommand{\newblock}{\relax}
\providecommand{\bibinfo}[2]{#2}
\providecommand{\BIBentrySTDinterwordspacing}{\spaceskip=0pt\relax}
\providecommand{\BIBentryALTinterwordstretchfactor}{4}
\providecommand{\BIBentryALTinterwordspacing}{\spaceskip=\fontdimen2\font plus
\BIBentryALTinterwordstretchfactor\fontdimen3\font minus
  \fontdimen4\font\relax}
\providecommand{\BIBforeignlanguage}[2]{{%
\expandafter\ifx\csname l@#1\endcsname\relax
\typeout{** WARNING: IEEEtran.bst: No hyphenation pattern has been}%
\typeout{** loaded for the language `#1'. Using the pattern for}%
\typeout{** the default language instead.}%
\else
\language=\csname l@#1\endcsname
\fi
#2}}
\providecommand{\BIBdecl}{\relax}
\BIBdecl

\bibitem{zhang2025notellm2}
C.~Zhang \emph{et~al.}, ``{NoteLLM-2}: Multimodal large representation models
  for recommendation,'' in \emph{Proc. KDD}, 2025, pp. 2815--2826.

\bibitem{zhao2026uninote}
J.~Zhao \emph{et~al.}, ``{UniNote}: A unified embedding model for multimodal
  representation and ranking,'' in \emph{Proc. KDD}, 2026, pp. 8555--8564.

\bibitem{li2015rank}
X.~Li, G.~Cong, X.-L. Li, T.-A.~N. Pham, and S.~Krishnaswamy, ``{Rank-GeoFM}: A
  ranking based geographical factorization method for point of interest
  recommendation,'' in \emph{Proc. ACM SIGIR}, 2015, pp. 433--442.

\bibitem{luo2021stan}
Y.~Luo, Q.~Liu, and Z.~Liu, ``{STAN}: Spatio-temporal attention network for
  next location recommendation,'' in \emph{Proc. WWW}, 2021, pp. 2177--2185.

\bibitem{du2023basm}
B.~Du \emph{et~al.}, ``{BASM}: A bottom-up adaptive spatiotemporal model for
  online food ordering service,'' in \emph{Proc. ICDE}, 2023, pp. 3549--3562.

\bibitem{sarwar2001item}
B.~Sarwar, G.~Karypis, J.~Konstan, and J.~Riedl, ``Item-based collaborative
  filtering recommendation algorithms,'' in \emph{Proc. WWW}, 2001, pp.
  285--295.

\bibitem{ning2011slim}
X.~Ning and G.~Karypis, ``{SLIM}: Sparse linear methods for top-{N} recommender
  systems,'' in \emph{Proc. ICDM}, 2011, pp. 497--506.

\bibitem{ying2018graph}
R.~Ying, R.~He, K.~Chen, P.~Eksombatchai, W.~L. Hamilton, and J.~Leskovec,
  ``Graph convolutional neural networks for web-scale recommender systems,'' in
  \emph{Proc. KDD}, 2018, pp. 974--983.

\bibitem{jiang2025vlm2vec}
\BIBentryALTinterwordspacing
Z.~Jiang, R.~Meng, X.~Yang, S.~Yavuz, Y.~Zhou, and W.~Chen, ``{VLM2Vec}:
  Training vision-language models for massive multimodal embedding tasks,'' in
  \emph{Proc. ICLR}, 2025, pp. 1255--1279. [Online]. Available:
  \url{https://proceedings.iclr.cc/paper_files/paper/2025/hash/04261fce1705c4f02f062866717d592a-Abstract-Conference.html}
\BIBentrySTDinterwordspacing

\bibitem{lin2025mm}
\BIBentryALTinterwordspacing
S.-C. Lin, C.~Lee, M.~Shoeybi, J.~Lin, B.~Catanzaro, and W.~Ping, ``{MM-Embed}:
  Universal multimodal retrieval with multimodal {LLMs},'' in \emph{Proc.
  ICLR}, 2025, pp. 44\,215--44\,234. [Online]. Available:
  \url{https://proceedings.iclr.cc/paper_files/paper/2025/hash/6d5d6afa9957cfc9142ba60e78a467e9-Abstract-Conference.html}
\BIBentrySTDinterwordspacing

\bibitem{zhang2025bridging}
\BIBentryALTinterwordspacing
X.~Zhang \emph{et~al.}, ``Bridging modalities: Improving universal multimodal
  retrieval by multimodal large language models,'' in \emph{Proc. CVPR}, 2025,
  pp. 9274--9285. [Online]. Available:
  \url{https://doi.org/10.1109/CVPR52734.2025.00866}
\BIBentrySTDinterwordspacing

\bibitem{li2026qwen3}
\BIBentryALTinterwordspacing
M.~Li \emph{et~al.}, ``{Qwen3-VL-Embedding} and {Qwen3-VL-Reranker}: A unified
  framework for state-of-the-art multimodal retrieval and ranking,''
  \emph{arXiv preprint arXiv:2601.04720}, 2026. [Online]. Available:
  \url{https://arxiv.org/abs/2601.04720}
\BIBentrySTDinterwordspacing

\bibitem{salton1988term}
G.~Salton and C.~Buckley, ``Term-weighting approaches in automatic text
  retrieval,'' \emph{Inf. Process. Manage.}, vol.~24, no.~5, pp. 513--523,
  1988.

\bibitem{zhang2024notellm}
C.~Zhang \emph{et~al.}, ``{NoteLLM}: A retrievable large language model for
  note recommendation,'' in \emph{Companion Proc. WWW}, 2024, pp. 170--179.

\bibitem{liu2024alignrec}
Y.~Liu \emph{et~al.}, ``{AlignRec}: Aligning and training in multimodal
  recommendations,'' in \emph{Proc. CIKM}, 2024, pp. 1503--1512.

\bibitem{liu2026gala}
J.~Liu \emph{et~al.}, ``{GALA}: Generative aligned learning for adaptive
  multimodal representation in the {Taobao Shangou} recommender system,'' in
  \emph{Proc. ICDE}, 2026, pp. 3848--3860.

\bibitem{shao2026dpgr}
L.~Shao \emph{et~al.}, ``{DPGR}: Dual-domain spatiotemporal generative
  retrieval for intent-aware local life service recommendation,'' in
  \emph{Proc. RecSys}, 2026, pp. 201--211.

\bibitem{jiang2026llm}
H.~Jiang \emph{et~al.}, ``{LLM}-aligned geographic item tokenization for
  local-life recommendation,'' in \emph{Proc. AAAI}, 2026, pp.
  14\,928--14\,936.

\bibitem{deng2023construction}
S.~Deng \emph{et~al.}, ``Construction and applications of billion-scale
  pre-trained multimodal business knowledge graph,'' in \emph{Proc. ICDE},
  2023, pp. 2988--3002.

\bibitem{li2026compressing}
\BIBentryALTinterwordspacing
D.~Li \emph{et~al.}, ``Compressing then matching: An efficient pre-training
  paradigm for multimodal embedding,'' in \emph{Proc. ACL}, 2026, pp.
  3707--3718. [Online]. Available:
  \url{https://aclanthology.org/2026.acl-long.169/}
\BIBentrySTDinterwordspacing

\bibitem{yang2020mixed}
J.~Yang \emph{et~al.}, ``Mixed negative sampling for learning two-tower neural
  networks in recommendations,'' in \emph{Companion Proc. WWW}, 2020, pp.
  441--447.

\bibitem{yang2020swing}
\BIBentryALTinterwordspacing
X.~Yang, Y.~Zhu, Y.~Zhang, X.~Wang, and Q.~Yuan, ``Large scale product graph
  construction for recommendation in e-commerce,'' \emph{arXiv preprint
  arXiv:2010.05525}, 2020. [Online]. Available:
  \url{https://arxiv.org/abs/2010.05525}
\BIBentrySTDinterwordspacing

\bibitem{covington2016deep}
P.~Covington, J.~Adams, and E.~Sargin, ``Deep neural networks for {YouTube}
  recommendations,'' in \emph{Proc. RecSys}, 2016, pp. 191--198.

\bibitem{li2019multi}
C.~Li \emph{et~al.}, ``Multi-interest network with dynamic routing for
  recommendation at {Tmall},'' in \emph{Proc. CIKM}, 2019, pp. 2615--2623.

\bibitem{badrinath2025omnisage}
A.~Badrinath \emph{et~al.}, ``{OmniSage}: Large scale, multi-entity
  heterogeneous graph representation learning,'' in \emph{Proc. KDD}, 2025, pp.
  4261--4272.

\bibitem{he2016vbpr}
R.~He and J.~McAuley, ``{VBPR}: Visual {Bayesian} personalized ranking from
  implicit feedback,'' in \emph{Proc. AAAI}, 2016, pp. 144--150.

\bibitem{wei2019mmgcn}
\BIBentryALTinterwordspacing
Y.~Wei, X.~Wang, L.~Nie, X.~He, R.~Hong, and T.-S. Chua, ``{MMGCN}: Multi-modal
  graph convolution network for personalized recommendation of micro-video,''
  in \emph{Proc. ACM Multimedia}, 2019, pp. 1437--1445. [Online]. Available:
  \url{https://doi.org/10.1145/3343031.3351034}
\BIBentrySTDinterwordspacing

\bibitem{zhang2021mining}
J.~Zhang, Y.~Zhu, Q.~Liu, S.~Wu, S.~Wang, and L.~Wang, ``Mining latent
  structures for multimedia recommendation,'' in \emph{Proc. ACM Multimedia},
  2021, pp. 3872--3880.

\bibitem{zhou2023tale}
X.~Zhou and Z.~Shen, ``A tale of two graphs: Freezing and denoising graph
  structures for multimodal recommendation,'' in \emph{Proc. ACM Multimedia},
  2023, pp. 935--943.

\bibitem{zhou2023bootstrap}
X.~Zhou \emph{et~al.}, ``Bootstrap latent representations for multi-modal
  recommendation,'' in \emph{Proc. WWW}, 2023, pp. 845--854.

\bibitem{liu2026camie}
\BIBentryALTinterwordspacing
X.~Liu \emph{et~al.}, ``{CAMIE}: Co-engagement-aware multimodal item embeddings
  for {Snap Dynamic Product Ads} retrieval,'' \emph{arXiv preprint
  arXiv:2608.30255}, 2026. [Online]. Available:
  \url{https://arxiv.org/abs/2608.30255}
\BIBentrySTDinterwordspacing

\bibitem{radford2021learning}
\BIBentryALTinterwordspacing
A.~Radford \emph{et~al.}, ``Learning transferable visual models from natural
  language supervision,'' in \emph{Proc. ICML}, 2021, pp. 8748--8763. [Online].
  Available: \url{https://proceedings.mlr.press/v139/radford21a.html}
\BIBentrySTDinterwordspacing

\bibitem{li2023blip}
\BIBentryALTinterwordspacing
J.~Li, D.~Li, S.~Savarese, and S.~Hoi, ``{BLIP-2}: Bootstrapping language-image
  pre-training with frozen image encoders and large language models,'' in
  \emph{Proc. ICML}, 2023, pp. 19\,730--19\,742. [Online]. Available:
  \url{https://proceedings.mlr.press/v202/li23q.html}
\BIBentrySTDinterwordspacing

\bibitem{liu2023visual}
\BIBentryALTinterwordspacing
H.~Liu, C.~Li, Q.~Wu, and Y.~J. Lee, ``Visual instruction tuning,'' in
  \emph{Advances in Neural Information Processing Systems}, vol.~36, 2023, pp.
  34\,892--34\,916. [Online]. Available:
  \url{https://doi.org/10.52202/075280-1516}
\BIBentrySTDinterwordspacing

\bibitem{behnamghader2024llm2vec}
\BIBentryALTinterwordspacing
P.~BehnamGhader, V.~Adlakha, M.~Mosbach, D.~Bahdanau, N.~Chapados, and
  S.~Reddy, ``{LLM2Vec}: Large language models are secretly powerful text
  encoders,'' in \emph{Proc. COLM}, 2024. [Online]. Available:
  \url{https://openreview.net/forum?id=IW1PR7vEBf}
\BIBentrySTDinterwordspacing

\bibitem{wang2024improving}
L.~Wang, N.~Yang, X.~Huang, L.~Yang, R.~Majumder, and F.~Wei, ``Improving text
  embeddings with large language models,'' in \emph{Proc. ACL}, 2024, pp.
  11\,897--11\,916.

\bibitem{wang2019kgat}
X.~Wang, X.~He, Y.~Cao, M.~Liu, and T.-S. Chua, ``{KGAT}: Knowledge graph
  attention network for recommendation,'' in \emph{Proc. KDD}, 2019, pp.
  950--958.

\bibitem{malkov2020efficient}
Y.~A. Malkov and D.~A. Yashunin, ``Efficient and robust approximate nearest
  neighbor search using hierarchical navigable small world graphs,'' \emph{IEEE
  Transactions on Pattern Analysis and Machine Intelligence}, vol.~42, no.~4,
  pp. 824--836, 2020.

\bibitem{johnson2021billion}
J.~Johnson, M.~Douze, and H.~J{\'e}gou, ``Billion-scale similarity search with
  {GPUs},'' \emph{IEEE Transactions on Big Data}, vol.~7, no.~3, pp. 535--547,
  2021.

\bibitem{googleopenlocationcode}
\BIBentryALTinterwordspacing
{Google}, ``{Open Location Code},'' {Accessed}: Nov. 30, 2026. [Online].
  Available: \url{https://github.com/google/open-location-code}
\BIBentrySTDinterwordspacing

\bibitem{oord2018representation}
\BIBentryALTinterwordspacing
A.~van~den Oord, Y.~Li, and O.~Vinyals, ``Representation learning with
  contrastive predictive coding,'' \emph{arXiv preprint arXiv:1807.03748},
  2018. [Online]. Available: \url{https://arxiv.org/abs/1807.03748}
\BIBentrySTDinterwordspacing

\bibitem{bai2025qwen3vl}
\BIBentryALTinterwordspacing
S.~Bai \emph{et~al.}, ``{Qwen3-VL} technical report,'' \emph{arXiv preprint
  arXiv:2511.21631}, 2025. [Online]. Available:
  \url{https://arxiv.org/abs/2511.21631}
\BIBentrySTDinterwordspacing

\bibitem{cormack2009rrf}
G.~V. Cormack, C.~L.~A. Clarke, and S.~B{\"u}ttcher, ``Reciprocal rank fusion
  outperforms {Condorcet} and individual rank learning methods,'' in
  \emph{Proc. ACM SIGIR}, 2009, pp. 758--759.

\end{thebibliography}

\end{document}